\PassOptionsToPackage{normalem}{ulem}

\documentclass[sigconf,screen]{acmart}
\AtBeginDocument{%
  }
\copyrightyear{2027}
\acmYear{2027}
\setcopyright{cc} 
\setcctype{by}
\acmConference[CHI '27]{Conference on Human Factors in Computing Systems}{May 10--14, 2027}{Pittsburgh, USA} 
\acmBooktitle{XXXXXX} \acmDOI{}
\acmISBN{XXXX}

\usepackage{enumitem}
\usepackage{xcolor}         
\usepackage{tcolorbox}      

\usepackage{subcaption}
\usepackage{multirow}
\begin{document}

\title  [My Idea, AI's Wording]{``My Idea, AI's Wording'': Authorship, Ownership, and Feedback Non-Uptake in LLM-Scaffolded Problem Posing}


\author{Shayla Sharmin}
\email{shayla@udel.edu}
\orcid{0000-0001-5137-1301}
\affiliation{%
  \institution{University of Delaware}
  \streetaddress{South College Avenue}
 \city{Newark}
  \state{Delaware}
  \country{USA}
 }

\author{Mohammad Fahim Abrar}

\email{fahim@udel.edu}
\orcid{0009-0009-5157-7807}
\affiliation{%
  \institution{University of Delaware}
  \streetaddress{South College Avenue}
 \city{Newark}
 \state{Delaware}
 \country{USA}
 }
\author{Mohammad Al-Ratrout}

\email{mratrout@udel.edu}
\orcid{0009-0002-0180-4345}
\affiliation{%
  \institution{University of Delaware}
  \streetaddress{South College Avenue}
 \city{Newark}
 \state{Delaware}
 \country{USA}
 }
\author{Aditya Raikwar}

\email{adirar@udel.edu}
\orcid{0009-0005-9427-9253}
\affiliation{%
  \institution{University of Delaware}
  \streetaddress{South College Avenue}
 \city{Newark}
 \state{Delaware}
 \country{USA}
 }
\author{Charles Hohensee}
\email{hohensee@udel.edu}
\orcid{0000-0001-5922-6686}
\affiliation{%
  \institution{University of Delaware}
 \streetaddress{South College Avenue}
  \city{Newark}
  \state{Delaware}
  \country{USA}
 }
\author{Roghayeh Leila Barmaki}
\email{rlb@udel.edu}
\orcid{0000-0002-7570-5270}
\affiliation{%
  \institution{University of Delaware}
 \streetaddress{South College Avenue}
  \city{Newark}
  \state{Delaware}
  \country{USA}
 }

\renewcommand{\shortauthors}{Sharmin et al.}
\begin{abstract}

Large language models (LLMs) support students in revising work, but improved artifacts do not reveal how revision work is divided between students and the LLM. Using problem posing, where participants create problems from scenarios, we examine behavioral authorship (who generated revision content), psychological ownership (whether participants felt the work was theirs), and feedback non-uptake (why feedback was not incorporated). We conducted a within-subjects study with 20 graduate students under Direct scaffolding, which supplied revision content, and Socratic scaffolding, which guided revision through questions. Direct scaffolding produced larger quality gains and shorter revision time, while most revision content came from the LLM; participants generated most content under Socratic scaffolding. Ownership ratings did not differ significantly between conditions; interviews suggested participants often located ownership in the problem idea rather than its wording. Non-revision reflected several participant-reported reasons. These findings suggest revision tools should show who contributed what, not only the final artifact.

\end{abstract}



\begin{teaserfigure} 
  \centering 
  \includegraphics[width=0.9\linewidth]{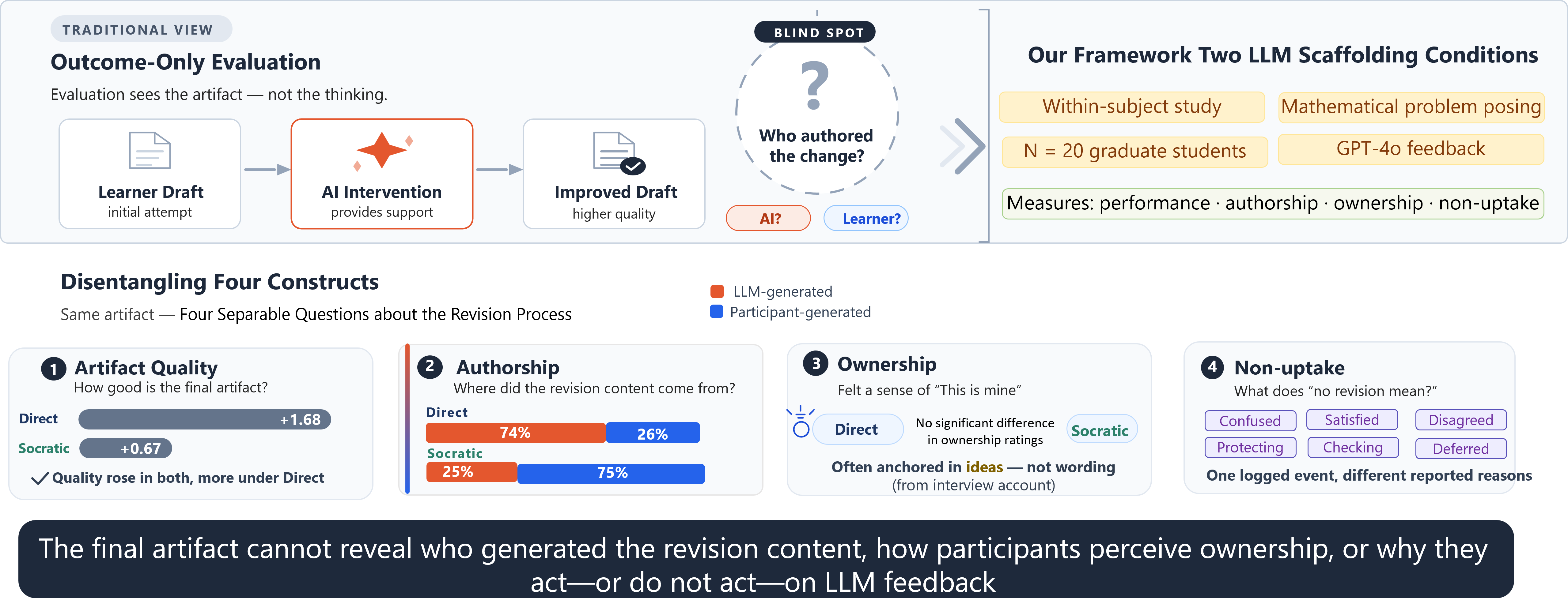} 
\Description{
Conceptual overview of the study. The top panel contrasts outcome-only evaluation, in which an improved artifact does not reveal who generated the revision content, with the present within-subject study comparing Direct and Socratic LLM scaffolding during mathematical problem posing. The lower panel summarizes four complementary aspects of the revision process. For artifact quality, both conditions improved problem quality, with larger gains under Direct scaffolding (+1.68) than under Socratic scaffolding (+0.67). For behavioral authorship, most revision content under Direct scaffolding was LLM-provided (74\%), whereas most revision content under Socratic scaffolding was participant-generated (75\%). Ownership ratings showed no statistically significant difference between Direct and Socratic conditions; interview accounts often located ownership in the underlying problem idea rather than its wording. For feedback non-uptake, the same observable behavior of making no revision reflected several participant-reported reasons, including confusion, satisfaction with the existing problem, disagreement, protecting the original idea, reassurance or checking, and deferred use. The figure emphasizes that the final artifact alone cannot reveal who generated revision content, how participants perceived ownership, or why they did or did not act on LLM feedback.}
\caption{Conceptual overview of the study. Direct scaffolding led to larger
quality gains and more LLM-provided content; under Socratic scaffolding,
participants wrote more of the revision themselves. Ownership ratings did
not differ significantly between conditions, and participants gave
different reasons for not revising.}
  \label{fig:teaser} 
\end{teaserfigure}

\maketitle
\section{Introduction}\label{sec:Introduction}

Large language models (LLMs) are increasingly used in educational settings
to support mathematical activities such as problem solving and problem posing. Problem posing, creating a mathematical problem from a given situation, can help reveal how learners understand and organize mathematical relationships~\cite{Mishra2015posing}. Problem posing supports mathematical learning by strengthening mathematics achievement and problem-solving ability~\cite{Calabrese2022ProblemPosing, Rosli2014ProblemPosing}. For example, a scenario in which nine friends each shake hands with every other friend involves the mathematical concept of combinations: counting how many distinct pairs can be formed from a group. A student can turn this situation into a problem, such as asking how many handshakes occur, and then use an LLM to revise the problem's wording, structure, or difficulty.

Unlike problem solving, where the task begins with a problem
to solve, problem posing requires participants to determine what the problem
itself should be: what information it should contain, what relationships it
should represent, what it should ask, and how difficult it should be. This
process requires participants to contribute not only the wording of a problem
but also its underlying idea and structure
~\cite{Mishra2015posing,Rosli2014ProblemPosing}. Problem posing therefore has both instructional and diagnostic value: it engages learners in constructing mathematical relationships while also providing insight into how they understand and organize those relationships~\citep{Cai2024posing, Walkington2026posing}.

During such revision, students may adopt LLM-provided language, modify or reject a suggestion, or generate their own alternative while still regarding the resulting artifact as their own. A final artifact can therefore show the outcome of LLM-supported revision without revealing how that outcome was produced: who generated the revision content, whether the resulting work is
perceived as one's own, or whether the LLM's feedback was incorporated ~\cite{draxler2024ghostwriter}.
LLM support can also reduce work that a person would otherwise perform independently, raising broader concerns about cognitive offloading and overreliance~\cite{risko2016cognitive,passi2022overreliance,Liu2026Overrealiance}.

These questions relate to three aspects of human--LLM interaction: \textbf{authorship}, \textbf{psychological ownership}, and \textbf{feedback
uptake}. Authorship describes how contribution to a resulting artifact is
attributed~\cite{he2025cocreation}. We use \textit{behavioral authorship} to refer to the observed source of revision content. Psychological
ownership refers to whether people experience the resulting work or idea as
their own~\cite{joshi2025ownership}, while feedback uptake captures whether
and how people respond to and incorporate feedback into their
work~\cite{Winstone2017feedbak}. Together, these concepts help us understand different parts of a participant's role in LLM-supported revision.

Human--LLM co-creation can involve people writing alongside language models,
requesting generated suggestions, selecting or editing LLM-generated content,
or choosing not to incorporate LLM suggestions into their work
~\cite{lee2022coauthor}. Our focus is on situations in which a participant
originates the underlying idea while an LLM provides content used to revise
how that idea is expressed. For example, a participant may
keep the question of how many handshakes occur among nine friends while
adopting clearer wording suggested by the LLM.

LLMs can support problem posing by generating or adapting educational
problems~\cite{logacheva2024personalized}. When an LLM instead supports the
revision of a problem initially posed by a participant, the participant may
retain the underlying problem idea while the LLM provides content used to
revise its wording or structure. Problem posing therefore provides a useful
setting for examining artifact improvement, the source of revision content,
and perceived ownership when the underlying idea and its revised expression
may involve different contributions.

The revision process introduces another ambiguity: sometimes the artifact does not change at all. A zero-change trial tells us that feedback was not incorporated, but not why. The participant may have been satisfied, confused, disagreed with the suggestion, or deliberately protected the original idea. Feedback research has long shown that receiving feedback does not guarantee its uptake and that rejecting feedback can itself be an intentional response~\cite{Price2011feedback, Winstone2012support, Winstone2017feedbak,hattie2007poweroffeedback}. Thus, both change and non-change require information about the process that produced them.

Building on scaffolding research, which emphasizes providing support while maintaining learner responsibility~\cite{wood1976role,reiser2004scaffolding}, we compare two forms of LLM support during problem-posing revision:  
\textbf{Direct scaffolding}, which supplies two complete alternative revisions, and \textbf{Socratic scaffolding}, which uses two guiding questions in a single feedback turn while leaving participants to generate the revised content.
This contrast lets us examine what happens when usable revision content is supplied versus withheld.

We conducted an exploratory, within-subjects study with 20 graduate students in computing to examine how participants revised problem-posing artifacts with two forms of LLM scaffolding. 
Our overarching research problem is how the human--LLM revision process unfolds beyond what can be inferred from the final artifact. We examine this process through complementary views of how revision content is produced, how participants experience ownership of the resulting work, and why feedback sometimes produces no observable revision. We combine problem artifacts, interaction logs, post-session surveys, and interviews to address three research questions:

\begin{itemize}
\item \textbf{RQ1.} How do participants revise problem-posing artifacts when LLM scaffolding directly provides revision content or guides revision through questions, in terms of who generates the revised content, artifact quality, and revision time?

\item \textbf{RQ2.} How do participants perceive ownership of their problem-posing artifacts when the LLM contributes revision content?

\item \textbf{RQ3.} What reasons do participants report for not incorporating LLM feedback?
\end{itemize}

Our study makes three contributions to understanding LLM-supported revision. First, we observe that better final artifacts can result from different ways of sharing revision work between participants and the LLM, so artifact quality alone does not show who generated the revision content. Second, prior work links psychological ownership to how much text people write themselves~\cite{lee2022coauthor}; our participants' accounts suggest that ownership may still come from the underlying idea even when the LLM provides much of the wording. Third, we observe that the same non-revision behavior can result from different reasons that interaction logs alone cannot reveal. Together, these findings provide a multidimensional view of LLM-supported revision and suggest that LLM scaffolds should make human and AI contributions more visible.

\section{Related Work}\label{sec:related}

\subsection{LLM-Supported Educational Work: Performance Is Not the Whole Story}

Large language models (LLMs) are increasingly used in education as tutors, writing partners, and scaffolding tools, providing explanations, feedback, and generated content across domains such as mathematics, writing, and programming~\cite{Han2024PTAuthorship}. By taking on parts of the generation and revision process, LLMs can make task completion more accessible and efficient while also changing what the participant must generate themselves.
A growing body of work shows that LLM support can improve immediate task performance and accelerate work across programming, mathematics, and writing~\cite{kazemitabaar2023studying, wang2025Authorship}. However, stronger performance while LLM support is available does not necessarily translate into stronger unassisted performance. For example, students who performed better with unrestricted GPT assistance later performed worse on unassisted assessments than students who had practiced without such support~\cite{Hamsa2025AIguidance}. These findings show why the quality of an LLM-assisted artifact should not automatically be interpreted as evidence of the participant's independent capability.

Prior work also shows that LLMs can take over parts of a task that participants might otherwise perform themselves, raising concerns about cognitive offloading and overreliance when participants can directly adopt LLM-generated explanations, code, or text~\cite{risko2016cognitive,passi2022overreliance,Liu2026Overrealiance}. This motivates examining the revision process alongside the resulting artifact. 

\subsection{Human--AI Co-Creation: Authorship, Ownership, and Agency}

Human--AI co-creation research shows that authorship depends on the type and perceived significance of a contribution, not only its amount. Idea generation and argument development
tend to receive more authorship credit than editing or stylistic
refinement~\cite{he2025cocreation}. People may also regard themselves as
the primary author even when AI contributes substantial text, publicly
claiming authorship while privately acknowledging the AI's
contribution~\cite{draxler2024ghostwriter}. These findings suggest that authorship attribution does not map straightforwardly onto how much content each collaborator produces.

Whereas authorship concerns attribution, psychological ownership concerns
whether people feel that an artifact or idea is theirs. Greater human
contribution and investment have been associated with stronger ownership:
in CoAuthor, ownership was related to the proportion of human-written text,
while editing accepted AI text did not substantially restore
it~\cite{lee2022coauthor}; detailed prompting has also been linked to
stronger ownership~\cite{joshi2025ownership}. Thus, ownership may depend not only on the resulting artifact, but also on users' perceived contribution and investment in producing it. 

Agency is a third, distinct
dimension: a user's ability to direct the interaction and shape the
outcome~\cite{rezwana2023cofi,draxler2024ghostwriter}. In LLM-assisted writing, opportunities to modify generated text have likewise been associated with perceived control and leadership during the interaction~\cite{draxler2024ghostwriter}. Agency therefore concerns influence over the production process and is related to, but not equivalent to, authorship or ownership.

Prior work has mainly examined writing, editing, selection, or prompting.
Less is known about settings in which people originate the underlying idea
but rely on LLM-provided content to express or revise it. Problem posing
allows us to examine the distinction between contribution to the underlying
idea and contribution to the final wording.

\subsection{LLM Scaffolding and Responsibility for Generating Revision Content}

Scaffolding is traditionally understood as temporary support that helps learners perform tasks they could not yet complete independently while gradually transferring responsibility to the learner~\cite{wood1976role,reiser2004scaffolding}. 
Van de Pol et al.~\cite{vandepol2010scaffolding} identify three core features of scaffolding: contingency, fading, and transfer of responsibility, and distinguish scaffolding means such as questioning, hints, and instruction. Thus, questioning is one form of support, but does not by itself represent the full scaffolding process.

Digital prompts also vary in how they guide learners, including whether they are generic or content-specific~\cite{thoman2025scaffolding}. Recent LLM tutoring research similarly contrasts giving answers with guiding learners through questions or hints. Dinucu-Jianu et al.~\cite{dinucu2025problem} train LLM tutors to withhold solutions and guide problem solving, Xi et al.~\cite{XI2026Socratic} compare Socratic questioning with direct answers, and Mao et al.~\cite{mao2026scaffolding} examine learners constructing responses in LLM-based Socratic dialogue. Güreş et al.~\cite{gures2026structuring} likewise show that different scaffolding approaches can shape learner activity even when task outcomes are similar. A related distinction appears in informal educational discourse, where learning-oriented uses of ChatGPT emphasize scaffolding and guided engagement, whereas productivity-oriented uses emphasize direct output generation~\cite{shayla2026youtube}. Across this work, a recurring design difference is whether support provides content that learners can directly use or instead prompts them to generate that content themselves.

Our study focuses on this specific dimension of scaffolding. We call the two conditions Direct and Socratic scaffolding: the Direct condition provides usable revision formulations, whereas the Socratic condition withholds such formulations and provides two guiding questions that leave the participant responsible for generating the revision. Unlike the multi-turn Socratic dialogues examined in prior work, our Socratic condition consisted of a single feedback turn. Feedback in both conditions was tailored to the submitted problem, but support was not faded across trials. We therefore use \textit{Socratic} to denote question-based guidance that withholds revision content, rather than a full Socratic dialogue.

The Interactive--Constructive--Active--Passive (ICAP) framework provides one way to interpret this distinction. ICAP distinguishes engagement with supplied information from constructive activity in which learners generate new content~\cite{chi2014icap}. In our setting, the Direct condition leaves less revision content for the participant to generate, whereas the Socratic condition leaves more of that formulation to the participant. Because we do not directly measure constructive engagement or learning, we use ICAP only as a conceptual lens for interpreting this difference.

\subsection{Feedback Uptake and Non-Uptake}

The value of feedback depends not simply on its delivery, but on how learners
interpret and respond to it. Learners may not act on feedback because they do
not understand it, lack strategies for using it, consider it irrelevant, or
deliberately disagree with it~\cite{Price2011feedback,Winstone2012support,
Winstone2017feedbak}. LLM feedback adds another possibility because it can
include complete revision content that participants can directly incorporate
into their work. Uptake can therefore involve not only responding to guidance
but also deciding whether to adopt LLM-provided content.

Feedback uptake is conceptually related to behavioral
reliance on AI because it captures whether participants act on AI-provided
content. However, trust and reliance are related but distinct: trust can guide
reliance without fully determining whether a user follows an AI
recommendation~\cite{lee2004trust,hoff2015trust,schreibelmayr2025trust}.
Recent work on AI-drafted text likewise operationalizes reliance behaviorally
through users' review, editing, and correction of AI-generated
content~\cite{grosswieser2026reliance}. People may also accept AI suggestions
when those suggestions are incorrect, illustrating the risk of
overreliance~\cite{bucinca2021trust}. We therefore treat feedback uptake as an
observable interaction behavior related to reliance on AI-provided content,
rather than as a direct measure of trust.

Non-uptake likewise does not necessarily indicate
disengagement or distrust. Learners may reject feedback after evaluating it, and the absence of an observable revision does not establish
that the feedback was ignored or not considered~\cite{Winstone2017feedbak}.
An unchanged artifact therefore indicates that feedback was not incorporated,
but does not reveal why. We examine participants' accounts of non-revision to
understand the different reasons that can underlie the same observable
behavior.

\section{Method}\label{sec:Method}

\subsection{Study Overview}

We conducted an exploratory, within-subjects study examining mathematical problem posing under two forms of LLM scaffolding. Each participant experienced both conditions, which differed primarily in whether we supplied (Direct) or withheld (Socratic) usable revision content. Our Institutional Review Board (IRB) reviewed and approved the study. Before data collection, we piloted the study procedure and interface to identify usability issues and made minor interface refinements, such as adjustments to text size and formatting.

\subsection{Study Context and Task}

Participants wrote mathematical word problems from two
everyday-life scenarios. The \emph{Handshake} scenario involves
graph/combination-based reasoning, where relationships among people can be
represented through pairings, whereas the \emph{Making Change} scenario
involves coin-change reasoning, where different denominations can be combined
to produce a required amount~\cite{Silber2021ProblemPosing}. In each trial,
participants were asked to create one mathematical word problem using the
information in the assigned scenario. They later received LLM feedback and
could revise the problem or leave it unchanged.
A third scenario, \emph{Food Drive}, was used only during training to familiarize participants with the problem-posing task and the LLM scaffolding interface.

\begin{tcolorbox}[
colback=white!100!gray,
colframe=gray,
title= Task Scenarios]

\textbf{\textit{Handshake---}}
``There are nine friends at a party. Each friend shakes hands with everyone
else when they arrive. Write one mathematical word problem using this
information in each trial.''


\textbf{\textit{Making Change---}}
``Sarah works at a small coffee shop in the mornings, where a small cup of
coffee costs \$1.59. A customer walks in, orders two small cups of coffee,
and hands Sarah a \$5 bill. When she opens the register, Sarah notices that
she only has half-dollars (50\text{¢}), dimes (10\text{¢}), and pennies
(1\text{¢}) in the register. Write one mathematical word problem using this
information in each trial.''

\textbf{\textit{Training session: Food Drive---}}
 ``Eight students are collecting food donations for their local food bank. The students were divided into two teams: Team 1, consisting of George, Mary, Andreas, and Helen, and Team 2, consisting of Rachel, Sam, Eric, and Michelle. Team 1 collected a total of 800 nonperishable food items, and Team 2 collected a total of 1200 nonperishable food items.''
\end{tcolorbox}

\subsection{System and Scaffolding Conditions}

\begin{figure*}[h]
  \centering
  \includegraphics[width=0.9\linewidth]{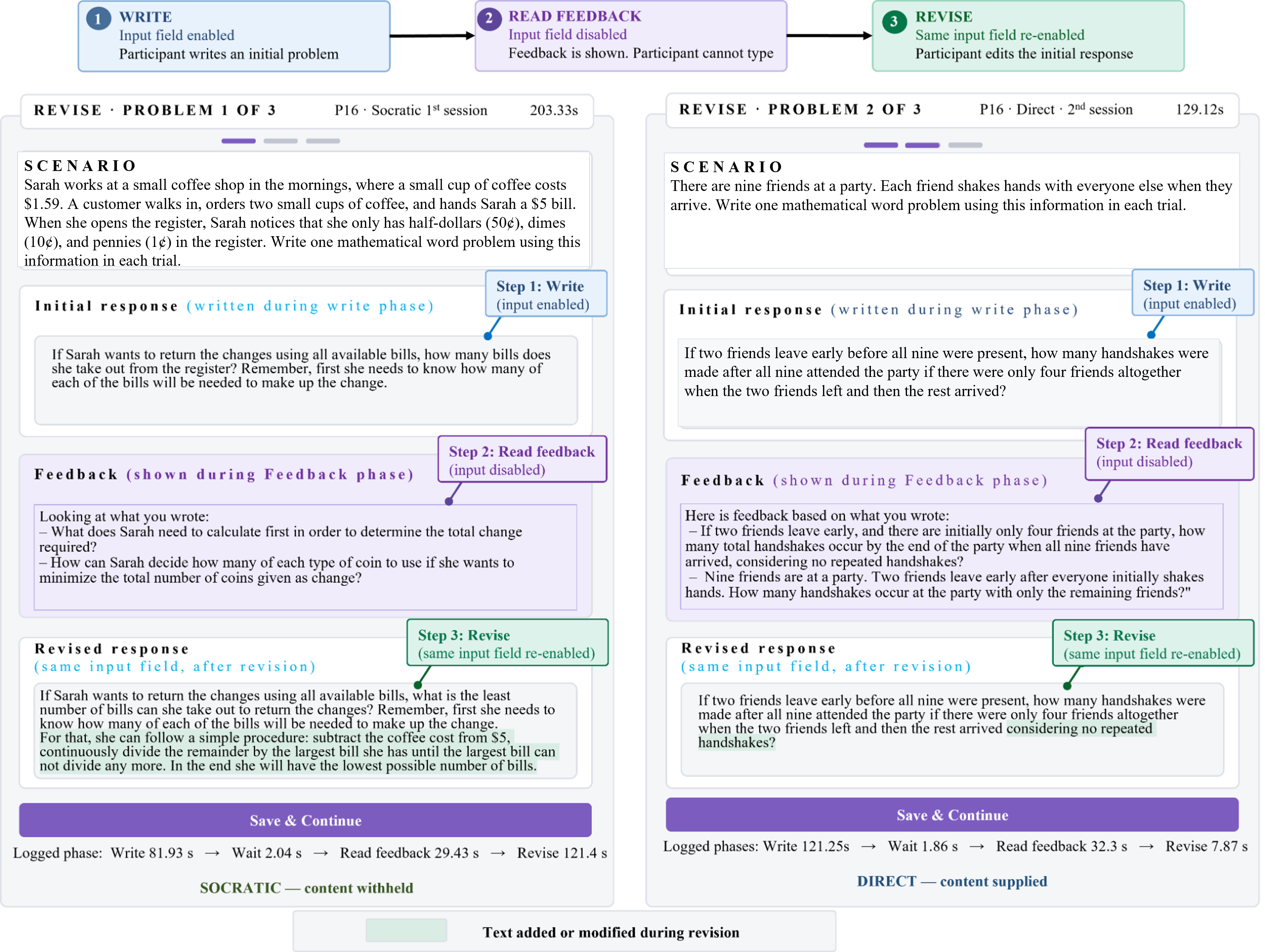}
  
\caption{Interface and interaction sequence for Socratic and Direct scaffolding (P16). Each trial followed three phases: writing an initial problem, reading LLM feedback, and entering a revision phase in which the response could be revised or left unchanged. The figure shows examples from the Making Change scenario under Socratic scaffolding (left) and the Handshake scenario under Direct scaffolding (right). Socratic feedback used guiding questions while withholding usable revision content, whereas Direct feedback supplied complete alternative revisions. Green highlighting marks text added or modified during revision. The interface is a recreated illustration; participant problems, LLM feedback, and logged phase times are reproduced from the study logs.}
\Description{Two annotated examples of the problem-posing interface for participant P16, with Socratic scaffolding on the left and Direct scaffolding on the right. A three-step sequence across the top explains the interaction. During Write, the input field is enabled, and the participant writes an initial problem. During Read Feedback, the input field is disabled, and LLM feedback is shown. During Revise, the same input field is re-enabled, and the participant may edit the initial response or leave it unchanged. Each example shows the scenario, initial response, LLM feedback, revised response, and logged phase durations. In the Socratic example, the feedback consists of two guiding questions that withhold usable revision content. In the Direct example, the feedback provides two complete alternative revisions. Green highlighting in the revised responses indicates text added or modified during revision.}
  \label{fig:Fig_interface}
\end{figure*}

Participants worked in a web system with a scenario panel, a text box for
their problem, and a feedback pane.~\autoref{fig:Fig_interface} presents two recreated interaction examples from P16 using study-log content. In the Socratic example, the LLM responds to a \emph{Making Change} problem with guiding questions, leaving the participant to formulate the revision. In the Direct example, it provides complete alternative formulations for a \emph{Handshake} problem, from which the participant incorporates part of the suggested wording.

Each session consisted of three trials, each producing one problem. After
submitting each initially posed problem, the system showed one feedback
message generated by GPT-4o via the OpenAI API
(temperature = $0.7$; max tokens = $350$).

\begin{figure*}[h]
\centering
\includegraphics[width=\linewidth]{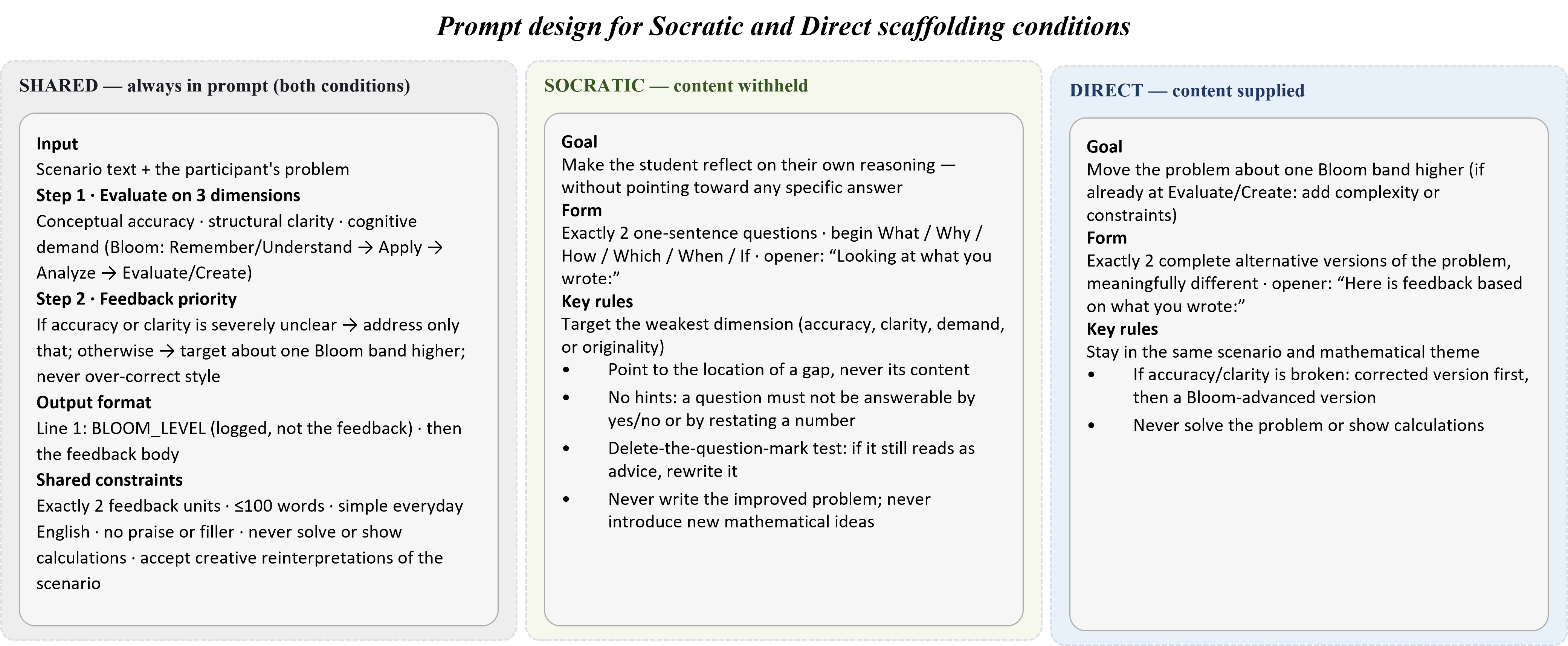}
\caption{Prompt design for the Socratic and Direct scaffolding conditions.}
\Description{Three-column summary of the LLM prompt design for the shared, Socratic, and Direct components. The shared prompt evaluates the participant's problem for conceptual accuracy, structural clarity, and cognitive demand using four ordered Bloom bands: Remember/Understand, Apply, Analyze, and Evaluate/Create. It prioritizes correcting accuracy or clarity problems before increasing cognitive demand and applies shared constraints, including two feedback units, a 100-word limit, plain language, and no solutions or calculations. The Socratic condition provides exactly two one-sentence guiding questions that point to gaps while withholding usable revision content and never writing an improved problem. The Direct condition provides exactly two complete alternative versions of the problem, aiming approximately one Bloom band higher when appropriate while remaining within the same scenario and mathematical theme and avoiding solutions or calculations.}
\label{fig:Fig_prompt_design}
\end{figure*}

In both conditions, GPT-4o first evaluated the submitted problem using the same criteria: conceptual accuracy, structural clarity, and cognitive demand based on Bloom's revised taxonomy~\cite{anderson2001taxonomy}, and followed the same decision rule, prioritizing corrections to accuracy or clarity before increasing cognitive demand. We operationalized the taxonomy as four ordered bands: \textit{Remember/Understand}, \textit{Apply}, \textit{Analyze}, and \textit{Evaluate/Create}, providing a consistent framework for increasing cognitive demand.
The primary manipulation concerned whether the scaffold supplied usable revision content or withheld that content through guiding questions (\autoref{fig:Fig_prompt_design}). In the Direct condition, the model returned two alternative versions of the problem,
aiming approximately one band above the model-assigned level; if the problem was already at the Evaluate/Create level, the model instead increased its complexity or constraints. In the Socratic condition, the model returned two one-sentence questions intended to prompt reflection without providing a complete revised problem.
Both conditions also used two feedback units, a 100-word response limit, and plain-language constraints.

\subsection{Participants}
Participants were recruited by email from an accessible pool of graduate computing students at the authors’ institution. Eligibility required graduate computing enrollment. Of 22 volunteers, 20 completed both conditions, consistent with prior reported norms for in-person within-subjects experiments in HCI~\cite{caine2016local}. Participants (15 M; 5 F) were 23–34 years old (\(M=29.7\)) and participated voluntarily without compensation. Median prior LLM use was 7/7 generally and 6.5/7 academically; problem-posing frequency and prior problem-creation experience were lower (medians 4 and 3, respectively).

\subsection{Procedure}
\begin{figure*} [h]
\centering
\includegraphics[width=\linewidth]{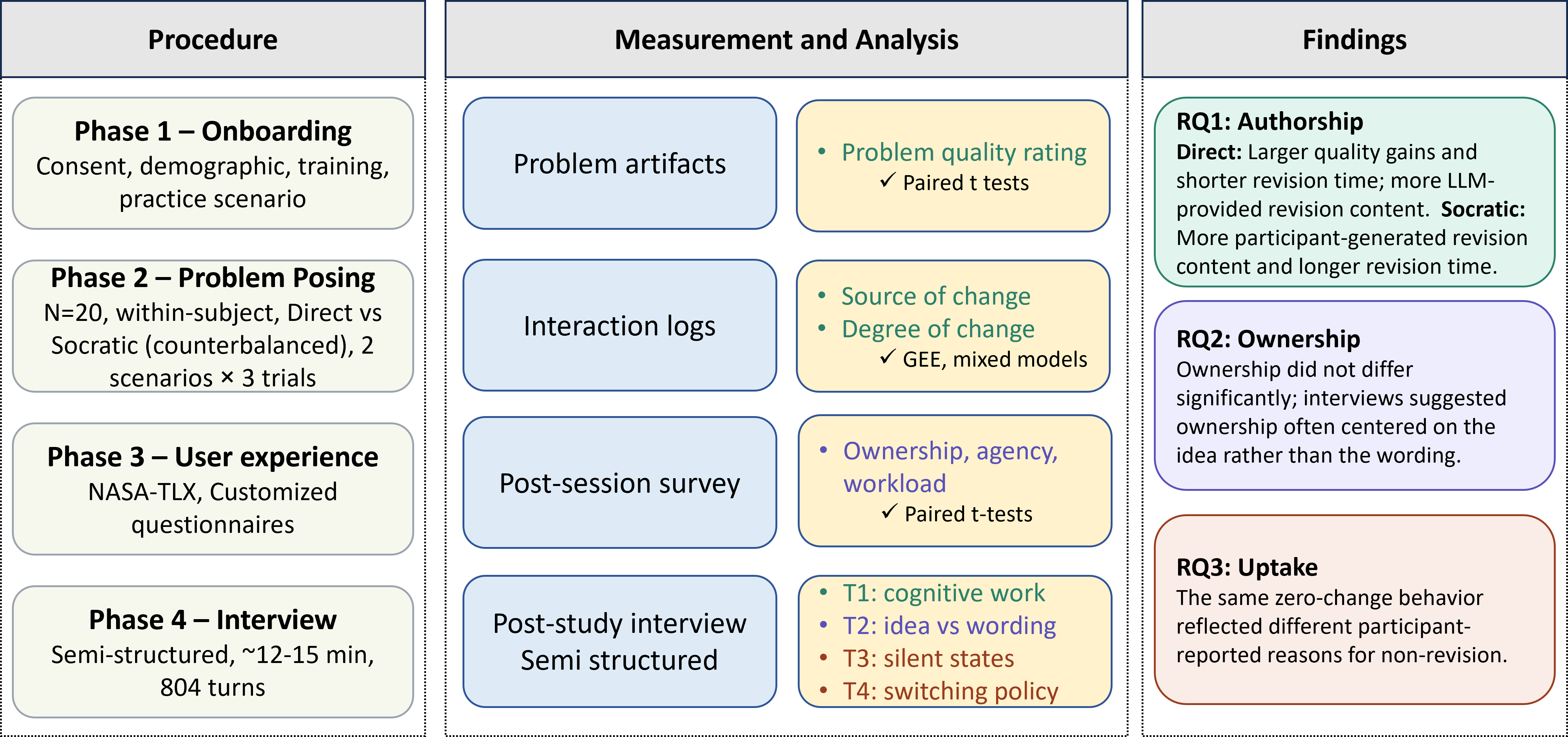}
  \caption{Overview of the study procedure, measures, analyses, and key findings across the three research questions.}
\label{fig:procedure}
\Description{Three-column overview of the study procedure, measurements and analyses, and key findings. The Procedure column shows four phases: onboarding and training; a within-subject problem-posing phase in which 20 participants completed Direct and Socratic scaffolding conditions in counterbalanced order across two scenarios with three trials each; post-session user-experience measures; and a final semi-structured interview. The Measurement and Analysis column links problem artifacts to problem-quality ratings analyzed with paired t-tests, interaction logs to revision-source and degree-of-change analyses using GEE and mixed models, post-session surveys to ownership, agency, and workload measures analyzed with paired t-tests, and post-study interviews to four qualitative themes: cognitive work, idea versus wording, silent states, and switching policy. The Findings column summarizes the three research questions. For RQ1, Direct scaffolding produced larger quality gains and shorter revision times with more LLM-provided revision content, whereas Socratic scaffolding involved more participant-generated revision content and longer revision times. For RQ2, ownership ratings did not differ significantly between conditions; interview accounts suggested that ownership often centered on the underlying idea rather than the wording. For RQ3, the same zero-change behavior reflected different participant-reported reasons for non-revision.}
\end{figure*}

The study procedure consisted of five phases: (1) onboarding and training, 
(2) the first LLM-assisted problem-posing session, 
(3) a post-session survey, 
(4) the second LLM-assisted problem-posing session followed by the same post-session survey, 
and (5) a post-study interview (\autoref{fig:procedure}).

\paragraph{\textbf{Phase 1--Onboarding and Training.}}

At the start of the session, participants completed a digital consent form and a demographic questionnaire. They were then introduced to mathematical problem posing and trained to use the LLM scaffolding interface. Using a separate \emph{Food Drive} scenario, participants practiced the full interaction sequence of posing a problem, requesting LLM feedback, and deciding whether and how to revise their response. They could ask questions during training until they felt comfortable with the task procedure.

Participants were explicitly instructed to treat four quality criteria as the goals of the problem-posing task and to aim for them throughout both experimental sessions: (i) \emph{accurate}, requiring a correct mathematical answer; (ii) \emph{clear}, understandable to others; (iii) \emph{challenging}, requiring more than one reasoning step; and (iv) \emph{original}, not simply restating the scenario. After receiving LLM feedback, participants could revise their problem based on the feedback or leave it unchanged.

\paragraph{\textbf{Phase 2--Session 1. Problem Posing}}
Participants completed the first of two experimental sessions. Each session paired one problem-posing scenario with one of the two LLM scaffolding conditions (Direct or Socratic). Both condition order and scenario order were counterbalanced across four sequences, with five participants assigned to each sequence.
In the session, participants followed the same interaction sequence:
(1) read the assigned scenario,
(2) press ``Start'' to begin the task,
(3) write a mathematical problem,
(4) request LLM feedback,
(5) review the feedback and decide whether and how to revise their problem, and
(6) save the final version.
This cycle was repeated three times sequentially, resulting in three problem-posing trials for the session.

\paragraph{\textbf{Phase 3--Post-session Survey.}}
After completing problem posing, participants rated the scaffold they had just used. 
All ratings were administered through Qualtrics.

\paragraph{\textbf{Phase 4--Session 2.}}
Participants then completed the second experimental session using the other LLM scaffolding condition and the other problem-posing scenario. The same three-trial procedure used in Session 1 in Phase 2 was repeated. Together, the two sessions ensured that each participant experienced both Direct and Socratic scaffolding under the counterbalanced within-subjects design. After Session 2, participants completed the same post-session survey from Phase 3 for the second scaffold.

\paragraph{\textbf{Phase 5--Post-study Interview.}}
Following both sessions and their post-session surveys, participants completed one semi-structured interview conducted by one author. Each interview lasted approximately 12--15 minutes and explored participants' experiences with the LLM scaffolding conditions (\autoref{app:interview protocol}).

\subsection{Data Collection}

All timing and keystroke data were logged locally; 
therefore, phase durations do not include network transmission delays. The time spent waiting for the model response was recorded as a separate phase and excluded from feedback reading time.

\begin{itemize}
    \item \textbf{Problem artifacts (120 trials):} For each trial, we captured the participant's original problem, LLM feedback, and the subsequent revision after receiving LLM scaffolding.

    \item \textbf{Interaction logs (120 trials):} The system generated a JSON log file after each session, recording phase-level timing (writing, waiting for feedback, reading feedback, and revising) and word counts for every trial. 

\item \textbf{Post-session survey ratings (40 responses):} Participants completed one survey after each condition assessing ownership, agency, scaffold perception, manipulation checks, and subjective workload.
    \item \textbf{Post-study interviews (20 interviews, 804 turns):} Interviews were audio-recorded and transcribed to capture participants' perceptions, strategies, and decision-making processes when using LLM scaffolding.
\end{itemize}

 \subsection{Measures and Analysis}

\paragraph{\textbf{Problem Quality.}}
We rated each problem's quality along four dimensions: conceptual accuracy and solvability, structural clarity, cognitive demand, and novelty (\autoref{app:problem posing rubrics}), each scored 0--2, yielding a total quality score from 0 to 8 \cite{cai2013mathematical,cai2023impact}.
One researcher rated all original and revised problems, and a second
researcher independently rated 20\% of the problems to assess inter-rater
reliability. Both raters were blinded to the LLM scaffolding condition and to whether each problem was an original or revised version during quality assessment. 
Inter-rater reliability was assessed using linearly weighted Gwet's AC2, which is appropriate for ordinal ratings and is less sensitive to imbalanced category distributions~\cite{gwet2008computing}. AC2 was .86 for conceptual accuracy and solvability, .70 for structural clarity, .89 for cognitive demand, and .85 for novelty.

We compared original and revised scores within conditions using participant-level paired \(t\)-tests and compared gains between conditions using a paired \(t\)-test on difference scores after aggregation. To assess detectable effects with the achieved sample, we conducted a sensitivity analysis following Lakens~\cite{lakens2022sample}; a two-sided paired comparison (\(\alpha=.05\), 80\% power) yielded a minimum detectable effect of approximately \(|d_z|=.66\). As a robustness check, we modeled trial-level quality gain using a Gaussian GEE with condition, scenario, and question position as predictors and participant as the clustering variable.

\paragraph{\textbf{Revision and Source Coding.}}

\begin{figure*}[h]
\centering
\includegraphics[width=0.9\linewidth]{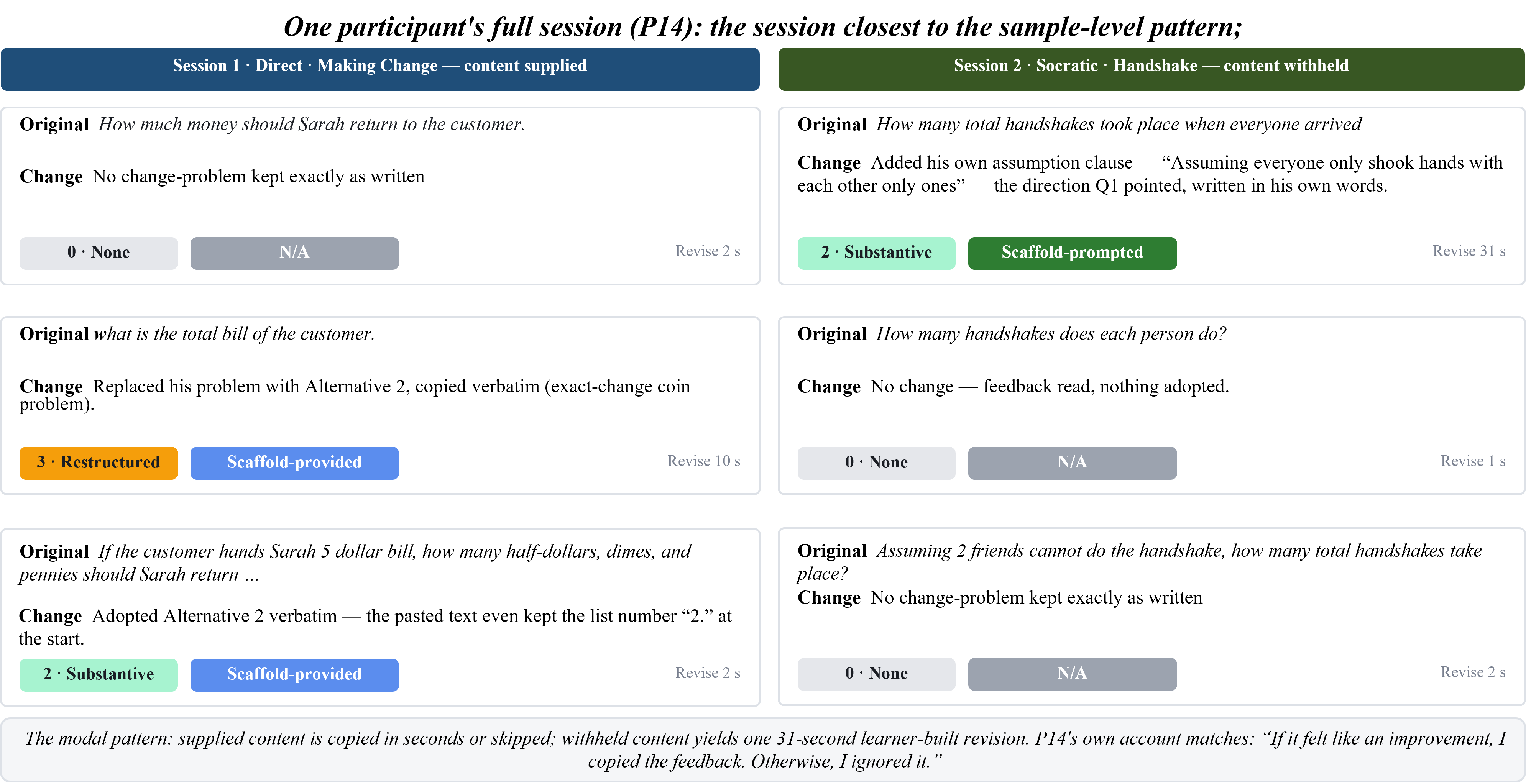}
  \caption{Trial-level example of revision and source coding for one participant across Direct and Socratic scaffolding (P14). Each trial shows the original problem, the observed change, degree of revision, source of revision content, and time spent in the revision phase.}
  \Description{Trial-level example from one participant comparing Direct and Socratic sessions. Three Direct trials are shown on the left and three Socratic trials on the right. Each trial displays the original problem, the observed change after feedback, the coded degree of revision, the coded source of revision content, and the revision time. In the Direct session, two trials use scaffold-provided revision content and are completed in a few seconds, while one problem remains unchanged. In the Socratic session, one trial contains a substantive, scaffold-prompted revision written by the participant in 31 seconds, while the other two problems remain unchanged. The figure illustrates how revision degree, revision source, and revision time can differ across trials and scaffolding conditions for the same participant.}
  \label{fig:Fig_M14_Scenario}
\end{figure*}

For every trial, we compared the original and revised problem and coded
two measures: (1) \emph{degree of revision} and (2) \emph{source of
revision} (\autoref{tab:uptake-coding}). Source coding captured the
source of newly generated revision content rather than the origin of the
underlying idea. The four source categories distinguished content
provided by the scaffold, content generated by the participant in a
direction prompted by the scaffold, content generated independently of
the scaffold, and revisions containing multiple sources.
\begin{table}[h]
\caption{Revision coding scheme.}
\label{tab:uptake-coding}
\footnotesize
\centering
\begin{tabular}{p{0.1\columnwidth}p{0.15\columnwidth}p{0.5\columnwidth}}
\toprule
\textbf{Measure} & \textbf{Code} & \textbf{Definition} \\
\midrule

\multirow{4}{=}{\textbf{Degree of\\Revision}}
& None
& No meaningful changes were made to the original problem; the revised version retained the same content, structure, and intent. \\

& Surface
& Only wording, grammar, or phrasing changed; the problem meaning remained the same. \\

& Substantive
& One or more problem elements (e.g., context, constraints, values, or requirements) changed while preserving the overall structure. \\

& Restructured
& The participant substantially rebuilt the problem, introducing a new structure or organization. \\

\midrule

\multirow{4}{=}{\textbf{Source \\of Revision}}
& Scaffold-provided
& Changed content was taken from the feedback message itself (copied or lightly reworded). \\

& Scaffold-prompted
& New content the participant wrote in the direction the feedback message pointed, but the message itself did not contain. \\

& Self-generated
& New content that the feedback message did not point toward at all. \\

& Mixed
& A combination of the above within one revision. \\

\bottomrule
\end{tabular}
\Description{Revision coding scheme with two dimensions: degree of revision and source of revision. Degree of revision has four levels: None for no meaningful change, Surface for wording-only changes, Substantive for changes to problem elements while preserving the overall structure, and Restructured for substantially rebuilding the problem. Source has four categories: Scaffold-provided for content contained in the feedback, Scaffold-prompted for participant-written content directed by but not contained in the feedback, Self-generated for content not suggested by the feedback, and Mixed for revisions combining multiple sources.}
\end{table}
For the binary behavioral-authorship analysis, self-generated and
scaffold-prompted revisions were grouped as participant-generated because
the participant generated the revised content in both cases, whereas
scaffold-provided revisions were treated as LLM-generated. Mixed
revisions were excluded from the binary analysis but retained in the
four-category source analysis. This allowed the binary analysis to
capture who generated the revised content while preserving distinctions
among different sources in the more detailed analysis.
\autoref{fig:Fig_M14_Scenario} illustrates how degree of revision and
source of revision were coded across trials for one participant under
both scaffolding conditions.
A second coder independently coded 30\% of the trials. Agreement was
substantial for both degree of revision ($\kappa=.783$) and source of
revision ($\kappa=.780$). After reliability was established, the primary
coder completed the remaining trials using the agreed codebook.



Because trials were nested within participants, we analyzed the binary revision-source outcome using logistic generalized estimating equations (GEE) with exchangeable correlation and participant-level clustering, reporting odds ratios (ORs) and 95\% confidence intervals (CIs). Bias-reduced GEE and a participant-random-intercept logistic mixed model served as sensitivity analyses. The four-category source distribution was tested using a participant-preserving permutation test and category-specific clustered logistic GEEs with Holm correction.
Any revision was analyzed using logistic GEE with condition, task position, and their interaction. Degree of revision was analyzed using a linear mixed model with condition and task position as fixed effects and a participant random intercept, with ordinal and participant-level nonparametric sensitivity checks.

\paragraph{\textbf{Revision Time.}}

Revision time was measured for all 120 trials as time spent in the revision
phase after feedback, regardless of whether the participant changed the problem.
Because revision times were right-skewed and nested within participants, we
analyzed log-transformed revision time using a linear mixed model with condition
and task position as fixed effects and a participant random intercept. We also
tested the condition-by-task-position interaction.

\paragraph{\textbf{Post-session survey:}} Ownership and agency were measured using three study-specific items each.
Ownership was measured using three items assessing whether the final problems retained participants' original ideas, felt like their own, and deserved full credit; agency was measured using three items assessing freedom to ignore feedback, whether feedback felt like a suggestion rather than a command, and perceived control over the problem-posing process. All ownership and agency items used 7-point agreement scales (1 = strongly disagree, 7 = strongly agree), and item responses were averaged within each construct. Subjective workload was measured using three task-relevant items adapted from NASA-TLX assessing mental demand, effort, and frustration, each rated from 0 to 100, which were averaged to form the workload score ~\cite{hart1988nasa}. 
Scaffold perceptions were measured using 7-point semantic-differential items, including confusing--clear, complicated--easy, and boring--exciting.
Exact wording of the post-session survey items is provided in~\autoref{app:survey-items}.
Condition differences in post-session ratings were tested using paired $t$-tests; paired effect sizes ($d_z$) and 95\% confidence intervals for mean differences were also reported. Holm correction was applied separately to the manipulation-check and scaffold-perception comparison families.

\paragraph{\textbf{Interview Analysis.}}

Interview transcripts were analyzed using a codebook-based hybrid deductive--inductive thematic analysis~\cite{braun2006using, fereday2006hybrid}. Initial coding was guided by the study research questions (e.g., scaffold use, ownership, and feedback uptake), while additional concepts were identified inductively from the data.
We iteratively developed and refined a codebook containing 33 codes with definitions, inclusion and exclusion criteria, and representative examples, and coded all transcripts. The codes were refined through repeated review of the data and then organized into four higher-level themes. Additional details of the interview analysis, including code definitions, participant counts, and representative quotes, are provided in~\autoref{app:interview-analysis}. 
Throughout the Results, we report the number of distinct participants contributing to each code rather than raw mention counts. 

The interviews were semi-structured: the guide specified core questions and probes, while their wording and follow-up order could be adapted to participants' preceding responses. We indicate whether comparisons emerged before the manipulation was disclosed in the debrief or in response to questions that explicitly asked participants to compare the two feedback conditions.
The interviews were not conducted as trial-by-trial stimulated recall. Participants recalled particular interactions when possible, and the interviewer clarified which condition (S for Socratic or D for Direct) they were referring to when needed. Accordingly, interview explanations for non-revision were analyzed as qualitative accounts of why non-uptake can occur, rather than as validated state labels assigned to each zero-change trial.

\section{Results}\label{sec:results}

\subsection{Behavioral Results}

\subsubsection{\textbf{Revision Activity, Quality Gains, and Sources of Revision Content}}

\begin{figure}[h]
  \centering
  \includegraphics[width=0.95\linewidth]{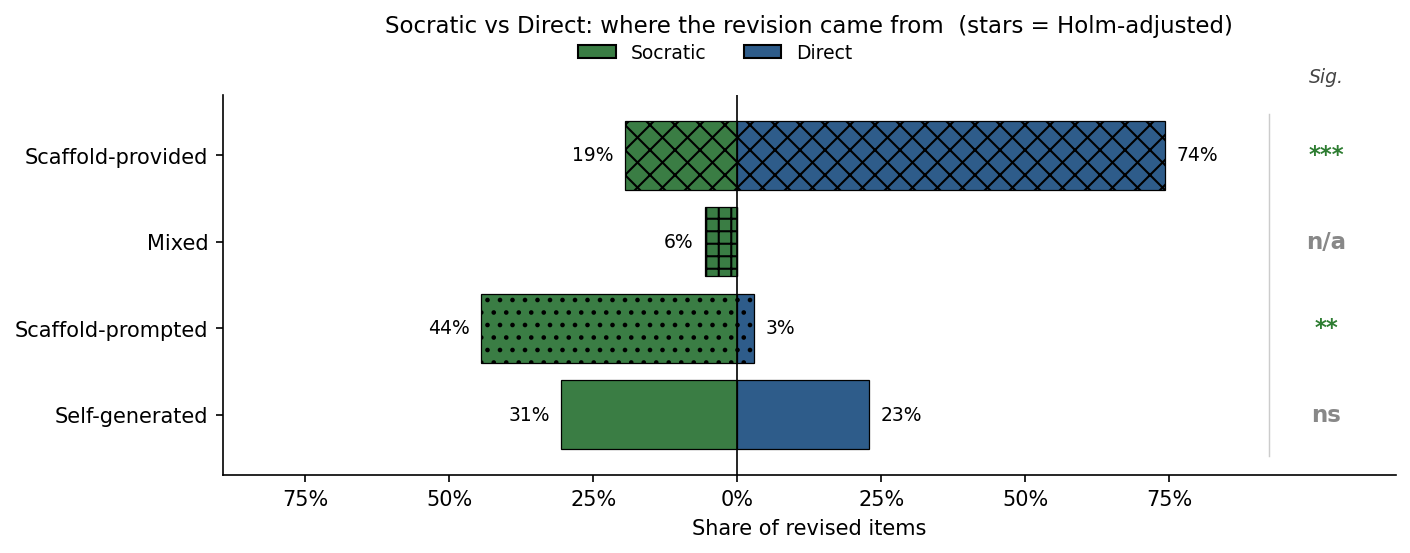}
  \caption{Source of revision among the 71 revised trials. Under Socratic scaffolding, 75\% of revised Socratic trials contained participant-generated content (self-generated or scaffold-prompted),
compared with 26\% under Direct. Under Direct, 74\% of revisions primarily used LLM-generated content supplied in the feedback message.}
  \Description{Diverging horizontal bar chart comparing the source of revised content between Socratic and Direct conditions. In Socratic, 44 percent of revised items are scaffold-prompted, 31 percent self-generated, 19 percent scaffold-provided, and 6 percent mixed. In Direct, 74 percent are scaffold-provided, 23 percent self-generated, and 3 percent scaffold-prompted. Scaffold-provided and scaffold-prompted revisions differ significantly between conditions, whereas self-generated revisions do not.}
  \label{fig:source}
\end{figure}

The participants revised their response in \emph{71} of the 120 trials
(59\%; 36 of 60 Socratic trials and 35 of 60 Direct trials).
We did not detect a condition difference in whether participants revised (GEE, $p = .85$) or in degree of revision (degree of revision, mixed model, $p = .78$).
Problem quality increased from 2.13 to 3.82 under Direct scaffolding
($M_{\mathrm{gain}}=1.68$, 95\% CI $[0.95,2.42]$, $d_z=1.07$,
$t(19)=4.78$, $p<.001$) and from 2.00 to 2.67 under Socratic scaffolding
($M_{\mathrm{gain}}=0.67$, 95\% CI $[0.30,1.04]$, $d_z=0.85$,
$t(19)=3.79$, $p=.001$). The gain was larger under Direct scaffolding
($\Delta M=1.02$, 95\% CI $[0.20,1.84]$, $d_z=0.58$,
$t(19)=2.59$, $p=.018$).
This condition difference remained significant in a robustness check accounting for scenario and question position (GEE, \(p=.003\)); scenario was also associated with quality gain (\(p=.021\)).
Although the conditions produced similar rates and degrees of revision, revisions differed sharply in where their new content came from (\autoref{fig:source}). 

In the Direct condition, 74\% of revisions primarily adopted scaffold-provided content. 
75\% of Socratic revisions contained participant-generated content (31\% self-generated and 44\% scaffold-prompted), while 6\% were Mixed and 19\% were scaffold-provided. 
For the binary behavioral-authorship analysis, which excluded the two Mixed revisions, 79\% of Socratic revisions were participant-generated compared with 26\% under Direct. 
The odds of a participant-generated revision were 11.1 times higher under Socratic scaffolding ($95\%$ CI $[3.3,37.9]$, $p<.001$).
A supplementary chi-square test of the full four-category source distribution also showed a strong association between condition and revision source ($\chi^2(3)=26.64$, participant-preserving permutation $p < .001$ given two expected cell counts below 5; Cram\'er's $V = 0.61$).

\subsubsection{\textbf{Revision Time: A Behavioral Measure, Not a Direct Measure of Effort}}
\begin{figure}[h]
  \centering
  \includegraphics[width=0.4\textwidth]{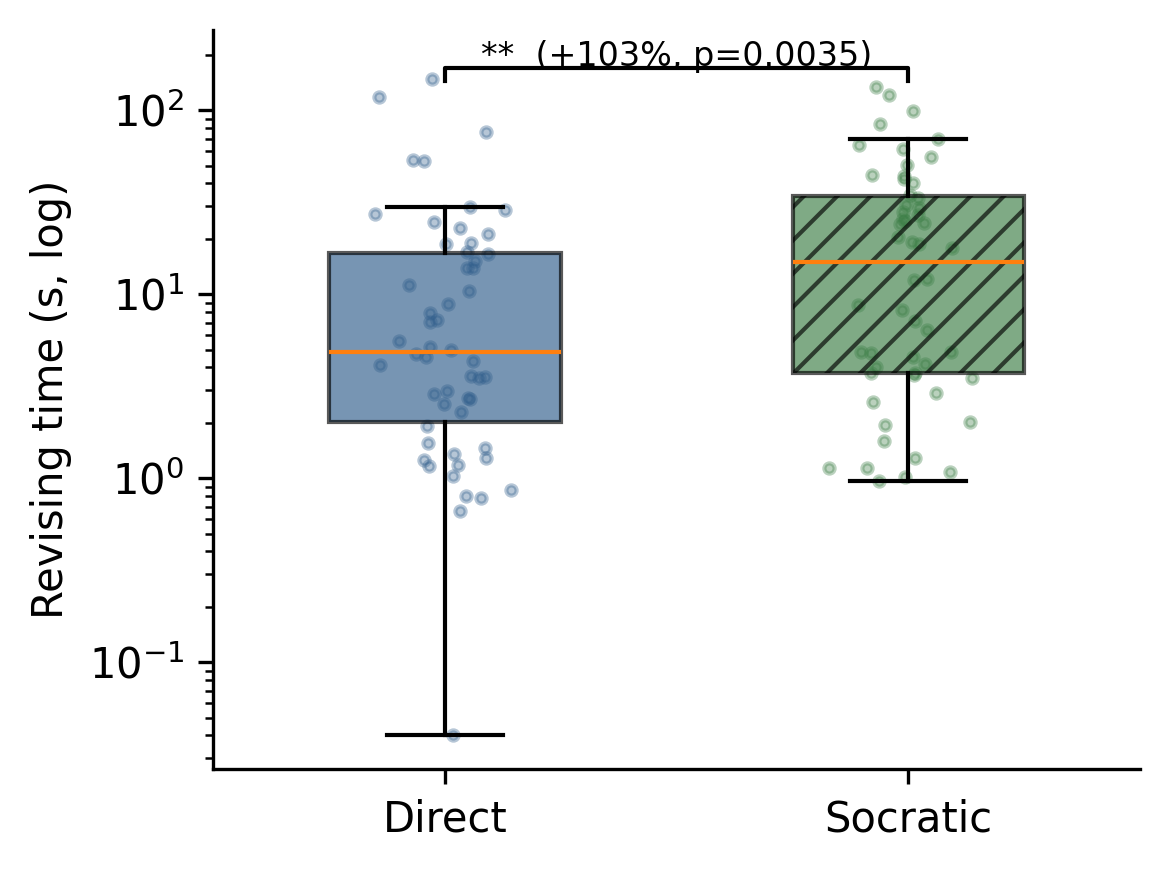}
  \caption{Revision time per trial by condition (log scale).
  Boxes show the median and interquartile range; dots are individual
  trials. Revisions took longer under Socratic scaffolding, where a larger proportion of revised content was participant-generated.}
  \Description{Boxplots on a logarithmic time scale compare revision times between Direct and Socratic conditions, with individual trial observations overlaid. Socratic revisions generally take longer than Direct revisions and show a higher median and broader upper range. Revision time was significantly longer under Socratic scaffolding, with p equal to 0.0035.}

  \label{fig:revtime}
\end{figure}

After controlling for task position, revision time was significantly longer under Socratic scaffolding
(mixed model, time ratio = 2.03, 95\% CI $[1.26,3.26]$, $p=.0035$;~\autoref{fig:revtime}),
with no significant condition-by-task-position interaction ($p=.52$).
On the first question, median revision time was 27 seconds under Socratic and 11 seconds under Direct.

\subsubsection{\textbf{Revision Activity Declined Across Repeated Tasks}}

\begin{figure}[H]
  \centering
  \includegraphics[width=0.6\linewidth]{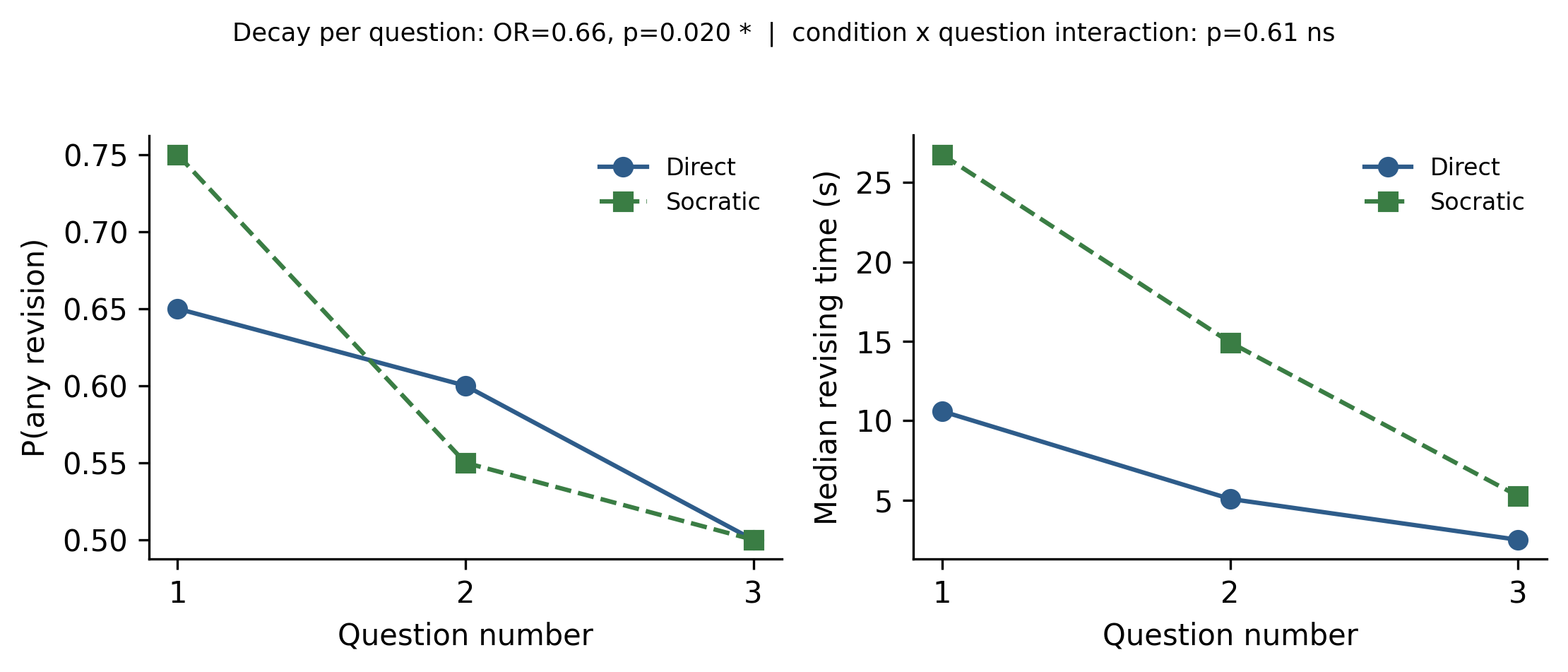}
  \caption{Decay across the three questions of a scenario: probability
  of any revision (left) and median revision time in seconds (right).
  Both measures declined across repeated questions, with similar patterns under the two conditions.}

  \Description{Two line charts show revision behavior across the three consecutive questions for Direct and Socratic conditions. The left chart shows the probability of making any revision declining across questions in both conditions, from approximately 0.65 to 0.50 for Direct and from 0.75 to 0.50 for Socratic. The right chart shows median revision time also declining, from about 11 to 3 seconds for Direct and from about 27 to 5 seconds for Socratic. The overall revision probability decreases significantly per question, with an odds ratio of $0.66$ and p equal to $0.020$, while the condition-by-question interaction for revision probability is not significant ($p=.61$).}

  \label{fig:depletion}
\end{figure}

Revision activity declined across the three questions. Each further question cut the odds of any revision by about one third
(OR = 0.66 per question, 95\% CI $[0.46,0.94]$, $p=.02$).
This decline did not differ significantly between conditions
(condition $\times$ task-position interaction, $p=.61$).
Median revision time declined from 27 to 5 seconds across the three Socratic questions,
and from 11 to 3 across the Direct ones (\autoref{fig:depletion}).

\subsection{\textbf{Post-Session Survey Results}}
The manipulation checks indicated that participants perceived the
scaffolding conditions as intended (\autoref{tab:survey}): Socratic
scaffolding was rated higher for asking questions, whereas Direct
scaffolding was rated higher for showing exactly how to revise.
Direct scaffolding also received higher post-session ratings for
clarity, ease, and excitement; these differences remained significant
after Holm correction.

Ownership and agency did not differ significantly between conditions.
Because these measures were collected once per condition rather than
for individual trials, they do not directly test whether the source of
a particular revision predicts perceived ownership or agency.
Subjective workload also showed no statistically significant condition
difference.

\begin{table}[h]
\scriptsize
\caption{Post-session survey results (paired $t$-tests, $n=20$).
Differences ($\Delta$) are Direct minus Socratic; $d_z$ are paired effect sizes. Holm-adjusted $p$-values
are reported for the manipulation-check and scaffold-perception comparisons;
ownership, agency, and subjective workload are unadjusted.
Stars mark significance: {*}$p<.05$, {**}$p<.01$, {***}$p<.001$.}
\label{tab:survey}

\resizebox{\columnwidth}{!}{%
\begin{tabular}{llrrrrrl}
\toprule
\textbf{Category} &
\textbf{Scale} &
\textbf{Direct} &
\textbf{Socratic} &
\textbf{$\Delta$ [95\% CI]} &
\textbf{$d_z$} &
\textbf{$t(19)$} &
\textbf{$p$} \\
\midrule

\multirow{2}{*}{Manipulation check}
& Asked questions
& 3.80 & 5.05
& $-1.25$ [$-2.22$, $-0.28$]
& $-0.60$ & $-2.69$ & .029* \\

& Showed exactly how
& 5.30 & 4.35
& 0.95 [0.10, 1.80]
& 0.52 & 2.33 & .031* \\

\midrule

\multirow{3}{*}{Scaffold perception}
& Clarity
& 5.85 & 4.50
& 1.35 [0.63, 2.07]
& 0.88 & 3.94 & .003** \\

& Ease
& 5.25 & 4.35
& 0.90 [0.21, 1.59]
& 0.61 & 2.71 & .028* \\

& Excitement
& 5.25 & 4.70
& 0.55 [0.04, 1.06]
& 0.50 & 2.24 & .037* \\

\midrule

\multirow{2}{*}{Ownership \& agency}
& Ownership (1--7)
& 5.42 & 5.50
& $-0.08$ [$-0.67$, 0.50]
& $-0.07$ & $-0.30$ & .769 \\

& Agency (1--7)
& 5.60 & 5.68
& $-0.08$ [$-0.61$, 0.45]
& $-0.07$ & $-0.33$ & .745 \\

\midrule

Subjective workload
& Workload (0--100)
& 42.28 & 49.80
& $-7.52$ [$-17.94$, 2.90]
& $-0.34$ & $-1.51$ & .148 \\

\bottomrule
\end{tabular}%
}

\Description{Post-session survey results comparing Direct and Socratic scaffolding for 20 participants. The table reports condition means, Direct-minus-Socratic mean differences with 95 percent confidence intervals, paired standardized effect sizes ($d_z$), $t$ statistics, and $p$-values. Holm-adjusted $p$-values are reported for the manipulation-check and scaffold-perception measures, whereas ownership, agency, and subjective workload are unadjusted. Socratic scaffolding was rated higher for asking questions, whereas Direct scaffolding was rated higher for showing exactly how to revise, clarity, ease, and excitement. No statistically significant condition differences were detected for ownership, agency, or subjective workload.}

\end{table}

\subsection{Interview Results: Why Feedback Was Used, Ignored, and Owned}
In reporting interview findings, we distinguish between differences participants described before the manipulation was disclosed in the debrief and responses elicited by questions that explicitly asked them to compare the two feedback styles.
\subsubsection{\textbf{``My idea, AI's wording'' --- where ownership lives.}}

Many participants distinguished ownership of the underlying idea from ownership of its wording. Seventeen of the twenty participants said the final problems still felt like their own. Ten participants described a distinction in which the underlying idea belonged to them even when wording came from the LLM. As one participant stated, ``The question was mine, the wording was AI'' (P15). Another similarly explained, ``It was my problem that I have created, but AI helped me'' (P05).
By contrast, six participants reported that some revised problems felt more like the AI's (P01: ``It's more of the AI-suggested problem''). Their explanations often referred to situations in which the AI appeared to change the underlying idea rather than simply rephrase the wording. Similarly, three participants reported intentionally ignoring feedback to preserve control over their own ideas (P08: ``I don't want the AI to affect my question'').

These accounts suggest that some participants located ownership primarily at the level of the underlying idea rather than the wording, offering one possible qualitative interpretation of why average ownership ratings remained relatively high despite substantial use of LLM-generated revision content. A counter-case makes the same point from the opposite direction: P10, who otherwise described Direct as leaving his ideas untouched, reported that Socratic feedback shifted his underlying idea rather than merely its wording, and it was this condition, not Direct, that changed how he felt about the problem's ownership. The idea-versus-wording distinction therefore emerged from participants' interview accounts rather than from a quantitative separation between the two conditions on the ownership survey.

\subsubsection{\textbf{Participants Described Direct as Easier to Act On and Socratic as Requiring More Thought}}

Many participants described the two scaffolding approaches as creating different revision experiences. Twelve participants described perceived differences between the two feedback styles before the manipulation was disclosed. Five participants, by contrast, reported experiencing the two feedback styles as essentially the same, indicating that the manipulation, although confirmed at the group level, was not salient to every participant. Rather than viewing one scaffold as simply better than the other, participants described Direct feedback as helping them refine an existing problem, whereas Socratic feedback encouraged them to rethink the underlying idea. As one participant explained, ``[Direct] didn't change any idea, just refined; [Socratic] suggests improving the idea itself'' (P10).
When the interviewer asked participants to compare the two styles, eight participants described Direct feedback as efficient and easy to act on, whereas five reported that the Socratic questions required them to think more carefully about their own problem. When asked to compare the two styles directly, one participant condensed the contrast into a single sentence: ``D [Direct] was easier to act on, but S [Socratic] made me think more'' (P04). Three participants (P04, P05, P10) voiced both sides of this contrast, suggesting a trade-off experienced within individual participants rather than a split between two preference groups.

One participant also described adapting his own strategy to the feedback style, explaining that after the first scenario he felt the AI was creating the question for him, so under Direct he ``got a bit more relaxed'' and simply tried to put in his ideas (P13). Ease, moreover, was not the same as freedom: when asked whether they had ever felt pressure to follow the feedback, six participants said yes, with reports spanning both conditions. As one participant explained about Direct, ``there was some\ldots one or two, where I had to think whether I should put on my questions, or I should put on the provided feedback'' (P09). Although post-session agency ratings did not differ between conditions, these interview accounts describe moments of perceived pressure that were not reflected in a condition-level agency difference.

\subsubsection{\textbf{Zero Change Is Not One Behavior}}

Across the 49 trials that ended without any observable revision, the interaction log recorded the same event: no change. Interview accounts, however, identified at least six qualitatively different reasons that can underlie non-revision. Participants reported confusion, explaining that the Socratic questions were difficult to interpret (P11: ``Instead of giving feedback, it was putting another question... very difficult to interpret''). Other accounts reflected satisfaction with the existing problem, conflict between the feedback and the intended solution (P06: ``It was kind of pushing me to put \$10 instead of \$5''), protecting the original idea from LLM influence (P08, quoted above), using the feedback only as reassurance (P18: ``It gave me some insurance''), or postponing the suggested change for future problems (P13).
These findings indicate that the same observable behavior, not revising, can correspond to qualitatively different reported reasons for non-revision.

\subsubsection{\textbf{Some Participants Described Context-Dependent Scaffold Preferences}}

Participants not only reflected on their experiences with the two scaffolds but also described contexts in which they would prefer one form of support over the other. Several participants described changes in their own revision behavior across successive tasks. Seven participants reported that the feedback became repetitive by the third question (P01: ``By the third time, it was pretty much the same thing''), while five described running out of new ideas (P03).
Eight participants additionally located the limit in the task rather than in themselves, describing the scenario as offering too little information to sustain three distinct problems: ``With just two sentences, it's hard to\ldots come up with three problems'' (P14). Which of the two scenarios felt narrow varied across participants, and only two participants reported both running out of ideas and a constraining scenario, suggesting that the observed decline in revision activity had both task-side and participant-reported explanations. In contrast, six participants reported becoming more fluent with practice.
Four participants described situations in which they would prefer each scaffold. They associated Direct feedback with routine or efficiency-oriented tasks, whereas Socratic feedback was described as more suitable for tasks they viewed as requiring originality or critical thinking. As one participant explained, research questions require Socratic feedback because ``it prompts critical thinking'' (P18).
Five participants further reported that their preferences depended on their role. As P04 explained, ``If I was a teacher, I would prefer D [Direct]... if I'm a student learning, I would prefer S [Socratic].'' These accounts indicate that some participants viewed scaffold preference as context-dependent rather than expressing a single preferred form of support.

\section{Discussion} \label{sec:discussion}

The human--LLM revision process cannot be understood from artifact-level outcomes alone. Artifact quality does not reveal who generated the revision content, revision source does not fully explain how participants experience ownership, and an unchanged artifact does not reveal why feedback was not incorporated. These layers are connected: the condition that supplied LLM revision content produced both larger artifact improvement and more LLM-provided revision content, while some participants' accounts linked feedback decisions to preserving their own ideas. We discuss these complementary views of the revision process in turn. 

\subsection{RQ1: Artifact Improvement Does Not Reveal Who Generated the Revision Content}
\label{sec:disc-authorship}

Our findings show that larger artifact improvement did not necessarily reflect greater participant contribution. Problem posing made this separation particularly visible because participants had to decide what the problem should contain, how its elements should relate, and how those ideas should be expressed. This allowed us to examine not only whether the final problem improved, but also who generated the content through which that improvement occurred. Because problem posing itself is an educational activity, this distinction matters beyond artifact quality: when an LLM supplies usable revision content, improvement in the final problem does not necessarily indicate that the participant performed the generative work involved in posing and revising the problem.

This extends prior work showing that access to LLMs can improve immediate task performance without necessarily indicating comparable gains in participants' independent capabilities~\cite{Hamsa2025AIguidance}. Our findings are consistent with this distinction and illustrate one process through which strong artifact-level performance can coexist with reduced participant contribution: some improvement may come from usable revision content supplied by the LLM rather than generated by the participant. This matters for evaluating educational AI because final artifact quality may reflect effective system support without indicating that the learner performed more of the generative work.

Revision time and interviews further suggest that Socratic scaffolding shifted more responsibility for generating revision content to participants. Revisions took longer under Socratic scaffolding, and participants described Direct feedback as ``easier to act on'' and Socratic questions as requiring them to formulate revisions themselves. Post-session workload ratings did not capture this difference, and revision time is not itself a measure of effort.

The ICAP framework offers one interpretation: withholding revision content may create more opportunity for constructive engagement~\cite{chi2014icap}. Our measures capture who generated the content, not engagement itself, so we use ICAP only as a conceptual lens. The pattern is also in line with scaffolding research showing that different forms of support can shape participant activity even when task outcomes are similar~\cite{reiser2004scaffolding,gures2026structuring}, although neither of our conditions faded support over time. This contrast parallels \citet{XI2026Socratic}, who compared Socratic questioning with direct answers, but our single-turn questions lacked the contingency that \citet{vandepol2010scaffolding} identify as central to scaffolding: they did not adapt to how participants responded, which may help explain why seven participants found them confusing.

\subsection{RQ2: Behavioral Authorship Is Not the Same as Psychological Ownership}
\label{sec:disc-ownership}

Quantitatively, behavioral authorship differed substantially between conditions, with more LLM-provided revision content under Direct scaffolding and more participant-generated content under Socratic scaffolding, whereas the observed ownership difference was very small and not statistically significant. Because revision source was coded per revision and ownership once per condition, these results show a condition-level authorship difference but do not establish that revision source predicts ownership of a particular artifact. Given the study's limited sensitivity to smaller effects, the ownership result should not be interpreted as evidence of equivalence. Interview accounts instead suggest that participants distinguished ownership of the underlying problem idea from its wording.
Prior human--LLM writing research suggests that delegating content generation can reduce psychological ownership, while greater human contribution and control can strengthen it~\cite{joshi2025ownership,lee2022coauthor}; declared authorship and felt ownership can also diverge, with people claiming authorship over LLM-generated text while reporting limited psychological ownership~\cite{draxler2024ghostwriter}.

In our problem-posing context, participants often described the problem as their own when the core idea remained theirs, even when they used LLM-provided revision content. This is consistent with psychological ownership theory, which links ownership to control, personal investment, and familiarity rather than production alone~\cite{pierce2003state}. However, participant-generated revision content did not always correspond to stronger ownership: P10 reported lower ownership when Socratic feedback shifted the problem's conceptual direction, even though the final revision was participant-generated. Our findings therefore add a distinction between contribution to an artifact's underlying idea and its wording, suggesting that revision source alone may not fully explain perceived ownership.

Agency provided a related perspective: although group-level agency ratings did not differ between conditions, six participants described feeling pressure to follow LLM suggestions. Thus, participants could retain ownership while still describing moments of reduced control.
This idea--wording distinction may differ in tasks where wording itself constitutes a substantive part of the contribution. Future work should examine whether delegating wording has different implications for psychological ownership in such contexts.

\subsection{RQ3: The Same Non-Uptake Behavior Can Have Different Explanations}
\label{sec:disc-nonuptake}

Our third finding shows why non-revision cannot be interpreted uniformly from behavioral logs alone. Although a zero-change trial appears as a single outcome, participants described at least six different reasons for non-revision, including confusion, satisfaction with the existing problem, disagreement, protecting the original idea, reassurance, and deferred use. These reasons can imply different forms of support: confusion may call for clearer guidance, whereas satisfaction or intentional rejection may not require additional intervention. Thus, the meaning of non-uptake depends on the reason behind the behavior, not only on whether a revision occurred.

Prior feedback research similarly shows that learners may not use feedback because they do not understand it, disagree with it, or find it unhelpful~\cite{jonsson2013facilitating}, and that rejection can reflect agency rather than disengagement~\cite{Winstone2012support}. Our findings extend this work by showing a methodological limitation of behavioral logs in LLM-supported revision: the same observable non-uptake behavior can reflect different participant-reported reasons that logs alone cannot distinguish. This matters for the interpretation of LLM-supported interactions because treating all non-revision as the same outcome can hide whether additional support is needed at all, and if so, what kind.

Feedback uptake is also related to behavioral reliance on AI, but should not be treated as a direct measure of trust. Reliance may depend on prior AI experience, AI literacy, perceived system competence, propensity to trust, and task context~\cite{hoff2015trust,schreibelmayr2025trust,grosswieser2026reliance}. Because we did not systematically measure these factors, the reported reasons should not be interpreted as a complete account of what determines feedback uptake or non-uptake.
\subsection{Design Implications for LLM Scaffolding}

For human-computer interaction (HCI), these findings suggest that LLM-supported revision
interfaces should make the revision process visible and preserve user control,
rather than focusing only on the quality of the final artifact. We derive
three implications.

\begin{enumerate}
    \item \textbf{Track contribution, not only outcome.}
    Because artifact improvement did not indicate who generated the revised
    content, LLM-supported revision tools could make the source of revision
    content visible alongside changes in artifact quality. For example, an
    interface might distinguish participant-written text from content adopted
    or adapted from an LLM suggestion, allowing both the final outcome and how
    it was produced to remain visible.

\item \textbf{Preserve conceptual intent.}
Participants often described ownership in terms of retaining the underlying
problem idea even when LLM-generated wording was used. Revision interfaces
could therefore distinguish surface wording edits from suggestions that change
problem content or structure, drawing on the distinctions in our
degree-of-revision coding (\autoref{tab:uptake-coding}). For example, an
interface could label suggestions as wording-level or content/structure-changing,
allow users to accept wording edits directly, and require a separate explicit
choice before applying changes to values, constraints, requirements, or the
overall problem structure.

    \item \textbf{Interpret non-uptake in context.}
    Participants reported different reasons for leaving an artifact unchanged,
    including confusion, satisfaction, disagreement, protection of the original
    idea, reassurance, and deferred use. Rather than treating non-revision as a
    uniform outcome, future LLM-supported revision tools could explore ways of
    distinguishing among these reasons before providing additional support.
    For example, lightweight options for indicating that a suggestion is
    unclear, unnecessary, inconsistent with the intended idea, or worth
    revisiting later could provide context that an unchanged artifact alone
    does not capture.
\end{enumerate}

\subsection{Limitations and Future Directions}
\label{sec:disc-limitations}

Our study included 20 computing graduate students from one institution, most with substantial prior LLM experience. This relatively homogeneous sample may have shaped how participants evaluated, adopted, or rejected LLM feedback, and participants with less experience using LLMs may interact with the two scaffolding approaches differently. Accordingly, the observed patterns of feedback uptake, perceived ownership, and responses to the two scaffolds may not generalize to learners with less LLM experience or different disciplinary backgrounds; our data do not establish the direction of these differences. The sensitivity analysis indicated approximately 80\% power only for within-participant effects around \(|d_z|=.66\) or larger. Smaller condition differences may therefore have gone undetected, so the non-significant ownership, agency, and workload findings should not be interpreted as evidence of equivalence.

The problem-posing context may also shape our findings. Participants often distinguished the underlying problem idea from its wording, allowing us to examine behavioral authorship and psychological ownership separately. This distinction may be less clear in tasks such as creative writing, where wording itself is part of the contribution. Future work should examine whether the relationship between LLM contribution and ownership differs across tasks. Although condition--scenario pairings were counterbalanced across participants, each participant encountered a given scenario under only one scaffolding condition; condition effects may therefore partly reflect scenario-specific responses to the scaffolds.

Behavioral authorship identifies who generated revision content, not who originated the underlying idea or reasoning. We grouped self-generated and scaffold-prompted revisions as participant-generated because participants produced the new content in both cases, while retaining the four-category analysis to distinguish them. Ownership was measured once per condition to avoid interrupting the task after every revision, so we cannot directly relate an individual revision’s source to its perceived ownership. Similarly, the six reasons for non-uptake came from retrospective interviews rather than trial-level reports and should be treated as possible explanations, not validated states for individual trials. Brief trial-level measures could examine both relationships more directly.

Direct scaffolding produced larger immediate quality gains, but its feedback targeted dimensions overlapping with the problem-quality evaluation. These gains therefore demonstrate greater immediate artifact improvement, not greater learning or independent ability. Without an unassisted condition or delayed measures, we cannot determine how either scaffold affects later independent performance, retention, or transfer. Future work should directly examine what participants can produce without LLM support after receiving different forms of scaffolding. Revision activity declined across later tasks, but participants reported fewer opportunities to generate new problems, making it difficult to separate changes in engagement from task constraints. Future studies could use scenarios with more comparable revision opportunities and examine whether reliance on LLM-generated revision content changes over repeated interactions or whether different scaffolding approaches are associated with later learning or transfer.

Finally, both conditions used GPT-4o, and the observed patterns may differ with other models or prompt implementations. Future work should replicate the study across models and tasks and examine how LLM scaffolding can respond to different reasons for non-uptake while preserving participants' intended problem direction.

 \section{Conclusion}

In LLM-supported problem posing, final artifact quality alone does not show how revision work was produced. Direct scaffolding produced larger immediate quality gains and shorter revision time, while Socratic scaffolding left more revision content for participants to generate. Interview accounts further suggest that participants could locate ownership in the underlying idea even when the LLM contributed wording. The same non-revision behavior also reflected different participant-reported reasons. Together, these findings show the value of examining LLM-supported revision through artifact quality, revision source, perceived ownership, and feedback non-uptake.

 \section*{Acknowledgment}
We used ChatGPT to review the clarity and structure of Figures 1--5 and to suggest shorter wording for some figure text. We created and edited Figures 1--5 in PowerPoint, and we manually reviewed and implemented all AI-assisted suggestions. We take full responsibility for the final content.
This work was supported by the National Science Foundation under grants \#2222661-2222663, \#2321274, and \#242600, and the United States Department of Agriculture (\#DE01.22). The authors also acknowledge funding from the Institute for Engineering-Driven Health at the University of Delaware and the National Science Foundation Accelerating Research Translation program under award \#2331440. Any opinions, findings, and conclusions expressed in this material are those of the authors and do not necessarily reflect the views of the funding organization.
 \bibliographystyle{ACM-Reference-Format}
\bibliography{bibfile}

\appendix

\section{Appendix: Problem Posing Quality Rubrics} \label{app:problem posing rubrics}
\subsection*{Dimension 1: Conceptual Accuracy and Solvability}

\textit{Definition:} The extent to which the question correctly 
represents the underlying domain concept and can be meaningfully 
answered using correct domain knowledge.

\textit{Rater instructions:} Does the question reflect accurate subject knowledge? Does it contain misconceptions or incorrect assumptions? 
Is it logically answerable given correct knowledge?

\begin{itemize}
    \item[0] --- Incorrect, misleading, or not meaningfully solvable
    \item[1] --- Partially correct; minor issues or ambiguity affect solvability
    \item[2] --- Fully correct and clearly solvable
\end{itemize}

\subsection*{Dimension 2: Structural Clarity}

\textit{Definition:} The degree to which the question is clearly worded, 
complete, and unambiguous.

\textit{Rater instructions:} Is the question easy to understand? 
Is essential information missing? Is the wording ambiguous or confusing?

\begin{itemize}
    \item[0] --- Unclear, incomplete, or confusing
    \item[1] --- Somewhat clear but contains ambiguity
    \item[2] --- Fully clear, well-structured, and complete
\end{itemize}

\subsection*{Dimension 3: Cognitive Demand}

\textit{Definition:} The level of thinking required to answer the question, 
mapped to Bloom's revised taxonomy~\cite{anderson2001taxonomy}.

\textit{Rater instructions:} Does the question require recall or deeper 
reasoning? Does it involve application, analysis, or problem-solving?

\begin{itemize}
    \item[0] --- Recall or basic understanding (Remember / Understand)
    \item[1] --- Application or moderate reasoning (Apply)
    \item[2] --- Higher-order thinking: analysis, evaluation, or creation
\end{itemize}

\subsection*{Dimension 4: Novelty and Originality}

\textit{Definition:} The extent to which the question is non-trivial 
and uniquely framed relative to the reading material provided.

\textit{Rater instructions:} Is the question common or textbook-like? 
Does it introduce a new perspective or creative framing not directly 
present in the text?

\begin{itemize}
    \item[0] --- Very common or generic
    \item[1] --- Some variation from standard formulations
    \item[2] --- Clearly novel or originally framed
\end{itemize}

\section{Appendix: Post-Session Survey Items}
\label{app:survey-items}

The following items were administered after each scaffolding condition.

\paragraph{\textbf{Ownership.}}
Participants rated the following items from 1 (strongly disagree) to
7 (strongly agree):
\begin{enumerate}
    \item The final problems kept my original ideas.
    \item I feel that the problems I submitted are truly mine.
    \item I feel I deserve full credit for the final problems.
\end{enumerate}

\paragraph{\textbf{Agency.}}
Participants rated the following items from 1 (strongly disagree) to
7 (strongly agree):
\begin{enumerate}
    \item I felt free to ignore the feedback and keep my own ideas.
    \item The feedback felt like a suggestion, not a command.
    \item I felt in control of the process while creating and refining my problems.
\end{enumerate}

\paragraph{\textbf{Subjective workload.}}
Participants rated the following items from 0 (very low) to
100 (very high):
\begin{enumerate}
    \item How much mental and thinking effort was required to create and refine your problems?
    \item How hard did you have to work mentally to reach your final problems?
    \item How frustrated, stressed, or annoyed did you feel during the task?
\end{enumerate}
\paragraph{\textbf{Manipulation checks.}}
Participants rated the following items on a 7-point agreement scale:
\begin{enumerate}
    \item The feedback asked me questions rather than telling me what to do.
    \item The AI showed me exactly how to improve my problem.
\end{enumerate}

\paragraph{\textbf{Scaffold perceptions.}}
Participants rated the scaffold using 7-point semantic-differential items:
\begin{itemize}
    \item Complicated--Easy
    \item Confusing--Clear
    \item Boring--Exciting
\end{itemize}
\section{Appendix: Interview Protocol}
\label{app:interview protocol}

After completing both sessions, participants completed one 12--15 minute semi-structured interview. The
questions below served as core prompts rather than a fixed script.
Wording, order, and follow-up questions were adapted to participants'
preceding responses. Questions explicitly comparing the two scaffolding
conditions were asked only after participants had experienced both.


\paragraph{Response to LLM feedback.}
\begin{enumerate}
    \item Did the feedback help you move forward, or did it sometimes interrupt what you were already thinking?
    \item After receiving feedback, did the problem still feel like your own? Why or why not?
\end{enumerate}

\paragraph{Comparing the scaffolding conditions.}
\begin{enumerate}\setcounter{enumi}{2}
    \item Thinking about the two feedback styles, how did they feel different to you?
    \item Which feedback style made you think more about your own problem? Which was easier to act on?
    \item If you did this task again, which feedback style would you prefer, and why?
\end{enumerate}

\paragraph{Ownership, agency, and feedback uptake.}
\begin{enumerate}\setcounter{enumi}{5}
    \item When you revised a problem, did the final version feel like your own? What influenced that feeling?
    \item Was there feedback you chose not to use? Why?
    \item Did you ever feel pressure to follow the feedback even when you did not want to?
\end{enumerate}

\paragraph{Debrief.}
After the interview, the interviewer explained the distinction between
the Direct and Socratic scaffolding conditions. Participants were asked
whether this description matched their experience and whether they had
noticed the difference during the task.

\section{Appendix: Interview Analysis Supporting Reported Findings}
\label{app:interview-analysis}

The four themes were organized from the broader interview codebook (\autoref{tab:interview-analysis}). The six reasons for non-uptake reported for RQ3 were RQ-specific analytic categories identified through the interview analysis and therefore do not correspond one-to-one with individual codebook codes (\autoref{tab:nonuptake-mapping}).

\begin{table*}[h]
\caption{Selected interview codes and analytic categories supporting the qualitative findings reported in the Results and Discussion. Participant counts indicate the number of distinct participants contributing to each code or category, rather than the number of interview mentions. The six non-uptake reasons are RQ3-focused analytic categories synthesized from coded interview accounts; they are not one-to-one equivalents of the underlying codebook codes. P\# and T\# stand for Participant number and corresponding turn number.}
\label{tab:interview-analysis}
\scriptsize
\renewcommand{\arraystretch}{0.95}
\setlength{\tabcolsep}{4pt}

\begin{tabular}{p{0.22\linewidth}p{0.28\linewidth}p{0.03\linewidth}p{0.39\linewidth}}
\toprule
\textbf{Finding / code} &
\textbf{Definition} &
\textbf{$n$/20} &
\textbf{Representative quote} \\
\midrule

\multicolumn{4}{l}{\textit{Scaffolding experience}}\\
\midrule

\texttt{perceives-modality-difference} &
Describes a difference between the two feedback styles before the manipulation was disclosed. &
12 &
``For the D ones\ldots there were two feedbacks there: one was a refinement, another was a completely new version of a problem.'' (P12, T26) \\

\texttt{socratic-deeper-thinking} &
Describes Socratic feedback as requiring more thought about the participant's own problem. &
5 &
``The Socratic one was helping me try to think deeper\ldots but [Direct] wasn't asking me to work my mind.'' (P16, T56) \\

\texttt{no-perceived-difference} &
Reports experiencing the two feedback styles as essentially similar. &
5 &
``Both seem same way\ldots in the both cases, I didn't find any kind of difference.'' (P07, T32) \\

\midrule
\multicolumn{4}{l}{\textit{Ownership and control}}\\
\midrule

\texttt{ownership-preserved} &
Describes the resulting problem as still their own despite LLM involvement. &
17 &
``It's still my original idea, but I would give some credit to AI as well.'' (P13, T44) \\

\texttt{AI-provides-wording} &
Distinguishes the participant's underlying idea from wording or phrasing supplied by the LLM. &
10 &
``The idea was mine, but the AI kind of refined the wording.'' (P07, T56) \\

\texttt{ownership-shift-to-AI} &
Describes reduced ownership when LLM feedback changes what the participant sees as the direction or substance of the problem. &
6 &
``For D, the idea is mine\ldots But for S\ldots I change my idea, because the AI\ldots shifts my idea.'' (P10, T16) \\

\texttt{feel-pressured-to-follow-AI} &
Describes feeling pressure to follow LLM feedback. &
6 &
``Honestly, yes, at both cases, I did feel [pressure to follow], and probably the second one more.'' (P01, T44) \\

\texttt{ignores-to-protect-ownership} &
Describes declining feedback in order to retain the participant's original idea or control over the problem. &
3 &
``For the case of direct model, I stuck with my own questions or own idea, and took a very less amount of feedback\ldots'' (P16, T38) \\

\midrule
\multicolumn{4}{l}{\textit{Experiences relevant to feedback non-uptake}}\\
\midrule

\texttt{socratic-confusing} &
Describes difficulty understanding what the Socratic feedback was asking the participant to do. &
7 &
``The first condition was more direct and encouraging\ldots the second one\ldots was a bit confusing.'' (P03, T36) \\

\texttt{AI-overrides-intent} &
Describes LLM feedback as conflicting with or moving away from the participant's intended problem or solution direction. &
8 &
``It was not a refinement of my own question.'' (P09, T69) \\

\texttt{seeks-AI-validation} &
Uses LLM feedback to check or validate the existing problem rather than primarily as content to incorporate. &
3 &
``AI feedback\ldots helped me to check whether my questions were better\ldots it gave me some confidence.'' (P09, T5) \\

\texttt{AI-overcomplicates-simple} &
Describes LLM feedback as adding unwanted complexity to a deliberately simple problem. &
2 &
``Particularly for easy questions\ldots AI tried to make the question much more harder, rather [than] keeping things simple.'' (P07, T58) \\

\texttt{socratic-prompts-solving} &
Interprets Socratic feedback as guidance for solving the problem rather than revising the posed problem. &
1 &
``Guiding me to how to answer the question\ldots not\ldots how to improve the question.'' (P02, T84) \\

\midrule
\multicolumn{4}{l}{\textit{Factors shaping scaffold use across tasks}}\\
\midrule

\texttt{scenario-constrains-ideas} &
Describes the assigned scenario as limiting the range of problems the participant could generate. &
8 &
``The nine friends problem\ldots was difficult for me to create, because there were not too much numbers.'' (P06, T34) \\

\texttt{scaffold-repetitiveness} &
Describes feedback as repetitive or insufficiently responsive across successive problems. &
7 &
``The second feedback it gave me felt like it was giving me the feedback for my first question, not the second one.'' (P15, T30) \\

\texttt{idea-depletion} &
Describes increasing difficulty generating additional ideas across successive problems within the same scenario. &
5 &
``Going towards the third question\ldots I had to mentally work out\ldots to come up with new questions.'' (P16, T12) \\

\texttt{role-dependent-preference} &
Describes scaffold preference as depending on the participant's goal or intended use. &
5 &
``If I don't need that same level of critical thinking\ldots I will go with D. But if I want\ldots critical thinking stuff, then I would go with S.'' (P18, T43) \\

\bottomrule
\end{tabular}

\Description{Selected interview codes supporting the qualitative findings reported in the paper. The table summarizes participants' experiences of the two scaffolding approaches, ownership and control, experiences relevant to feedback non-uptake, and factors shaping scaffold use across tasks. Counts represent distinct participants rather than numbers of mentions. The RQ3 non-uptake reasons reported in the paper were synthesized from coded interview accounts and are not treated as one-to-one equivalents of individual codebook codes.}
\end{table*}

\begin{table*}[h]
\caption{RQ3-focused synthesis of participant-reported reasons or experiences
associated with feedback non-uptake. These categories were synthesized from
coded interview accounts and were not assigned as trial-level states to
individual zero-change trials.}
\label{tab:nonuptake-mapping}
\scriptsize
\renewcommand{\arraystretch}{1.05}
\begin{tabular}{p{0.16\linewidth}p{0.35\linewidth}p{0.41\linewidth}}
\toprule
\textbf{Reported reason} &
\textbf{Interpretation} &
\textbf{Representative interview evidence} \\
\midrule

Confusion &
The participant did not understand the feedback or what action it was asking
them to take. &
``Mostly because I didn't understand the... feedback.'' (P02, T66) \\

Satisfied with existing problem &
The participant considered the existing problem adequate and therefore saw no
need to revise it. &
``I felt like mine was appropriate, and it didn't need any more additional
aspects to it.'' (P05, T56) \\

Conflict with intended direction &
The feedback conflicted with the participant's intended problem, solution, or
direction. &
``It was kind of pushing me to put \$10 instead of \$5, but I want to keep the
customer's total money same.'' (P06, T66) \\

Protecting the original idea &
The participant intentionally retained the existing problem to preserve the
original idea or control over it. &
``I don't want the AI to affect my question.'' (P08, T136) \\

Reassurance or checking &
The participant used feedback to check or validate the existing problem rather
than necessarily revise it. &
``If I was already confident about my questions, I didn't check into this.''
(P09, T17) \\

Deferred use &
The participant regarded the suggestion as more appropriate for a later problem
rather than the current revision. &
``I was thinking that it would be appropriate for the third one, because we're
going gradually from easy to hard.'' (P13, T48) \\

\bottomrule
\end{tabular}
\Description{Table summarizing six participant-reported reasons or experiences associated with feedback non-uptake: confusion, satisfaction with the existing problem, conflict with the intended direction, protecting the original idea, reassurance or checking, and deferred use. For each category, the table provides an interpretation and representative interview evidence. The categories were derived from interview accounts and were not assigned as trial-level states to individual zero-change trials.}
\end{table*}

\end{document}